\documentclass[10pt,conference]{IEEEtran}
\IEEEoverridecommandlockouts

\usepackage{cite}
\usepackage{amsmath,amssymb,amsfonts}
\usepackage{algorithmic}
\usepackage{graphicx}
\usepackage{array}
\usepackage{tabularray}
\usepackage[section]{placeins}
\usepackage{stfloats}
\usepackage{textcomp}
\usepackage{xcolor}
\usepackage{xurl}
\usepackage{enumitem}
\usepackage[most]{tcolorbox}
\usepackage{tabularx}

\renewcommand{\footnoterule}{%
    \kern-3pt
    \hrule width 3cm
    \kern 2.6pt
}

\graphicspath{{figures/}}

\newtcolorbox{answerbox}[1]{
    enhanced,
    colback=black!4,
    colframe=black!70,
    boxrule=0.8pt,
    arc=3pt,
    left=6pt,
    right=6pt,
    top=5pt,
    bottom=5pt,
    fontupper=\normalfont\rmfamily\normalsize,
    before upper={\textbf{#1:}\ },
}

\def\BibTeX{{\rm B\kern-.05em{\sc i\kern-.025em b}\kern-.08em
    T\kern-.1667em\lower.7ex\hbox{E}\kern-.125emX}}

\begin{document}

\title{How Are AI Policies Maintained in\\ Open-Source Software? A Preliminary Study}
\author{%
\IEEEauthorblockN{Ko Hamada}
\IEEEauthorblockA{\textit{Kyushu University} \\
Japan \\
hamada@posl.ait.kyushu-u.ac.jp}
\and
\IEEEauthorblockN{Sota Nakashima}
\IEEEauthorblockA{\textit{Kyushu University} \\
Japan \\
nakashima@posl.ait.kyushu-u.ac.jp}
\and
\IEEEauthorblockN{Masanari Kondo}
\IEEEauthorblockA{\textit{Kyushu University} \\
Japan \\
kondo@ait.kyushu-u.ac.jp}
\and
\IEEEauthorblockN{Yasutaka Kamei}
\IEEEauthorblockA{\textit{Kyushu University} \\
Japan \\
kamei@ait.kyushu-u.ac.jp}
}

\maketitle

\begin{abstract}
Open-source software projects increasingly adopt AI policies to establish shared expectations about acceptable AI use and contributor responsibilities.
To continue governing AI-assisted contributions effectively, policies require ongoing updates as AI technologies, their applications, and associated risks evolve.
Despite the need for such updates, little is known about how they are maintained in practice.
To fill the research gap, we empirically investigate the prevalence of policy updates, types of policy modifications, and the contributors involved in maintenance.
To support this analysis, we construct a large-scale dataset consisting of 1,090 AI policy files from 1,012 engineered GitHub repositories.

Our findings show that (1) 19.8\% of repositories update their AI policies at least once after adoption, and 35.6\% of those update them repeatedly; (2) AI policies are often modified by strengthening specific requirements on AI use (49.1\%), whereas changes to project stances toward AI use are uncommon; and (3) maintenance is predominantly human-driven (87.4\%), with core developers accounting for 72.9\% of human-authored updates.
Our findings provide a basis for studying the long-term evolution of AI policies and developing automated tools to support continued maintenance.
\end{abstract}


\section{Introduction}
\label{sec:introduction}

Generative AI (GenAI) is increasingly integrated into software development workflows, with AI coding agents (e.g., Claude Code) submitting pull requests and reviewing code~\cite{robbes2026TOSEM,li2025ARXIV,nakashima2026ARXIV,watanabe2025TOSEM}.
GenAI can accelerate software development and make it easier to contribute to projects~\cite{baltes2026ARXIVBurden,fang2026ARXIV,github2026blog}.
The increased volume of contributions overwhelms maintainers' limited review capacity, leaving insufficient time to thoroughly assess every submission~\cite{yang2026ASE,github2026blog}.
Moreover, AI-generated contributions may contain low-quality content (i.e., \textit{AI Slop})~\cite{nakashima2026ARXIV,watanabe2025TOSEM,huang2026MSR,baltes2026ARXIVBurden}.

In response to concerns about AI-assisted contributions, open-source projects have begun to establish AI policies, defined as any set of rules governing AI usage for contributors~\cite{hora2026ICSME}.
To address maintainers' concerns (e.g., review burden and accountability), some projects require AI disclosure and human review~\cite{hora2026ICSME,yang2026ASE}.
The adoption of these policies can affect subsequent development practices, including maintainer engagement, increased AI disclosure, richer review interactions, and improved code quality~\cite{chen2026ARXIV}.

Adopting an AI policy alone is insufficient for sustained AI governance.
As GenAI technologies, their applications, and associated risks evolve, effective governance needs to adapt accordingly~\cite{reuel2024ARXIV}.
For example, one project required thorough review of AI-generated code before submission, yet maintainers found that some contributors submitted such code without fully understanding it~\cite{llamaCppPR18388}.
In response, the project tightened its policy by prohibiting predominantly AI-generated PRs and requiring contributors to explain their code~\cite{llamaCppPR18388}.
This case shows that AI policies may need to evolve after adoption.

Establishing empirical knowledge of how AI policies are maintained in practice is a first step toward supporting this continued evolution.
Such knowledge can inform practitioners' maintenance practices and provide researchers with a basis for studying the long-term evolution of AI policies and developing automated maintenance tools.
However, empirical evidence on AI policy maintenance practices remains scarce.

In this work, we provide an early empirical characterization of how AI policies are maintained in open-source projects.
To support this empirical analysis, we construct a large-scale dataset of 1,090 AI policy files from 1,012 engineered GitHub repositories.
We start with a preliminary question (PQ) on the prevalence of AI policy maintenance, then examine how AI policies are modified (RQ1) and who maintains them (RQ2).

\begin{itemize}[leftmargin=1.3em, itemsep=0pt, parsep=0pt, topsep=2pt]
\item \textbf{\textit{PQ}: To what extent are AI policies modified?}
Of 979 GitHub repositories with traceable policy histories, 194 (19.8\%) update their policies at least once after adoption.
Of these, 125 (64.4\%) update their policies once and 69 (35.6\%) update them two or more times.
Even at this early stage, AI policies are already being revised after adoption.
\end{itemize}

\begin{itemize}[leftmargin=1.3em, itemsep=0pt, parsep=0pt, topsep=2pt]
\item \textbf{\textit{RQ}\textsubscript{1}: How are AI policies modified?}
This RQ reveals modification behaviors for updating AI policies.
The knowledge can help practitioners anticipate required maintenance activities and provide a basis for long-term policy evolution.
We identify 11 modification behaviors.
Updates often tighten specific requirements on AI use (49.1\%), while changes in project stances on AI use are uncommon.

\item \textbf{\textit{RQ}\textsubscript{2}: Who maintains AI policies?}
Examining the involvement of human developers and coding agents provides insight into human oversight of policy updates and the distribution of maintenance responsibilities among contributors.
We find 87.4\% of update commits are made by human developers, while 12.6\% are made by coding agents.
Core developers account for 72.9\% of human-authored commits, indicating concentrated maintenance responsibility.
\end{itemize}

\smallskip
In summary, this study makes the following contributions:

\begin{itemize}[leftmargin=1.3em, itemsep=0pt, parsep=0pt, topsep=2pt]
    \item We construct a large-scale dataset of over 1,000 AI policy files~\cite{hamada2026replication}, providing a foundation for future studies.
    \item We provide empirical evidence on AI policy maintenance, including its prevalence, modification behaviors, and the developers involved in maintenance.
    \item We outline future research on AI policy maintenance.
\end{itemize}

\section{Related Work}
\label{sec:related-work}
In this section, we discuss the related work and position our study within the literature.

\subsection{Adoption and Impact of Generative AI}
Prior studies~\cite{robbes2026TOSEM,he2026MSR,fang2026ARXIV,github2026blog,baltes2026ARXIVBurden} explored the adoption and impact of GenAI in software development.
Its adoption can accelerate software development.
He et al.~\cite{he2026MSR} found that adopting Cursor significantly increases development velocity.
GenAI can also lower barriers to software contribution, making it easier for developers to participate in open-source development~\cite{fang2026ARXIV,github2026blog}.
However, this growth can increase review burden for maintainers.
Baltes et al.~\cite{baltes2026ARXIVBurden} characterize \textit{AI Slop} as low-quality AI-generated content that is cheap to produce but costly for maintainers to assess.

\subsection{AI Policies and AI Governance}
Open-source projects use governance documents (e.g., \path{CONTRIBUTING.md} and \path{CODE_OF_CONDUCT.md}) to address challenges such as unclear contribution processes~\cite{elazhary2019ICSME} and inappropriate community behavior~\cite{tourani2017SANER}.
Similarly, with the growing use of GenAI, AI policies have been introduced in open-source projects~\cite{hora2026ICSME} to address challenges associated with AI-assisted contributions, such as increased review burden~\cite{github2026blog,yang2026ASE}.
Prior studies~\cite{hora2026ICSME,yang2026ASE,chen2026ARXIV} have examined how open-source projects address these challenges through AI policies.
Hora and Robbes~\cite{hora2026ICSME} characterized the rules specified in AI policies, including whether AI-assisted contributions are permitted, whether AI usage must be disclosed, and whether human involvement is required.
Yang et al.~\cite{yang2026ASE} further identified maintainers' concerns surrounding GenAI contributions and the governance strategies used to address issues such as review burden, accountability, and verification.
Chen et al.~\cite{chen2026ARXIV} examined the effects of AI policy adoption and found changes in subsequent development practices, including maintainer engagement, increased AI disclosure, richer review interactions, and improved code quality.
However, these studies have largely focused on policy adoption and its effects on development practices, leaving how AI policies are maintained underexplored.
Our study addresses this gap by examining how AI policies are maintained.

\section{Data Collection}
\label{sec:data-collection}

\begin{figure*}[!t]
    \centering
    \includegraphics[width=1.0\textwidth]{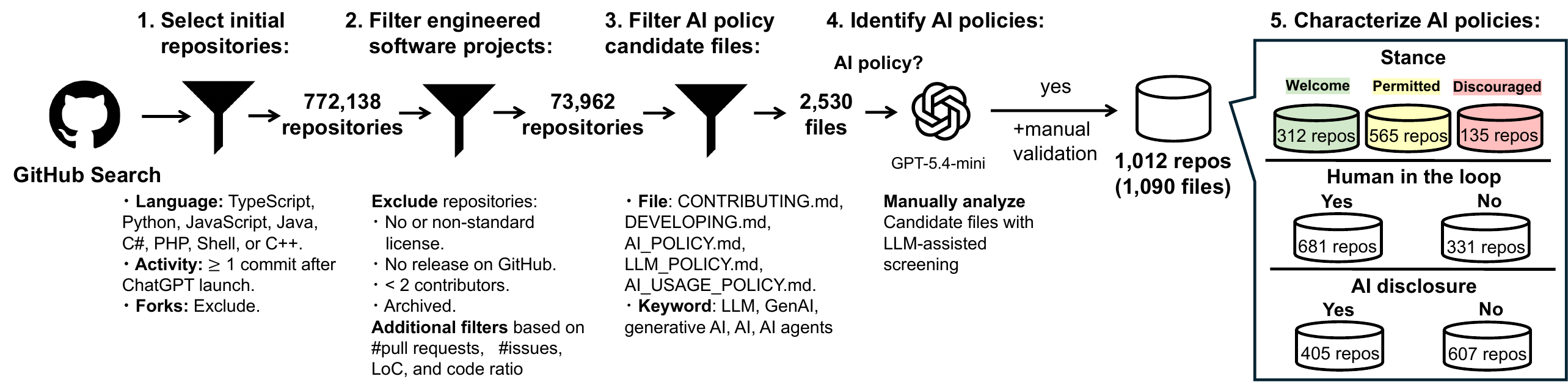}
    \caption{Overview of our data collection process.}
    \label{fig:data-collection-process}
\end{figure*}

Our data collection consists of five steps, as shown in Figure~\ref{fig:data-collection-process}.
Below, we describe each step in detail.

\smallskip
\noindent\textbf{\textit{Step 1: Select initial repositories.}}
We choose GitHub as our study platform because it is the largest and most widely used platform for hosting open-source software.
Using the GitHub search tool by Dabi{\'c} et al.~\cite{dabic2021MSR}, we select non-fork repositories whose primary language is among the eight most popular in the 2025 Octoverse report~\cite{github2025octoverse}: TypeScript, Python, JavaScript, Java, C\#, PHP, Shell, and C++.
We further require at least one commit after the launch of ChatGPT on 30 November 2022 to ensure that repositories remained active after the emergence of GenAI tools.
The initial sample, collected on 16 June 2026, comprises 772,138 repositories.

\smallskip
\noindent\textbf{\textit{Step 2: Filter engineered software projects.}}
To focus on ``engineered'' software projects~\cite{munaiah2017EMSE}, we apply the filtering procedure used in prior work~\cite{xiao2026TSE}.
First, we inspect each repository's license and exclude repositories that have no license, whose license is categorized as \textit{Other} in the GitHub search tool, or whose license is not typically used for software projects (e.g., SIL Open Font License 1.1).
We then exclude repositories that are archived, lack a GitHub release, or have fewer than two contributors.
Finally, we filter repositories by development activity and source code size.
To select repositories with sufficient activity, we calculate language-specific first-quartile ($Q_1$) thresholds for pull-request count, issue count, code ratio and lines of code (LoC), and exclude repositories that fall below the threshold for any measure.
After filtering, 73,962 repositories remain.

\smallskip
\noindent\textbf{\textit{Step 3: Filter AI policy candidate files.}}
Following prior work~\cite{hora2026ICSME}, we use two complementary methods to identify files that might contain AI policies.
We search all directories and match file names and keywords case-insensitively.
First, we collect contribution guidelines (i.e., \path{CONTRIBUTING.md} or \path{DEVELOPING.md}) and retain files containing at least one AI-related term: \textit{LLM}, \textit{generative AI}, \textit{GenAI}, \textit{AI}, or \textit{AI agents}.
Second, we collect explicit AI policy files (i.e., \path{AI_POLICY.md}, \path{LLM_POLICY.md}, or \path{AI_USAGE_POLICY.md}).
In total, we identify 2,530 candidate files.

\smallskip
\noindent\textbf{\textit{Step 4: Identify AI policy files.}}
Following prior work~\cite{hora2026ICSME}, we define an AI policy as any set of rules governing AI usage for contributors.
We retain files containing an AI policy according to this definition and exclude files that only mention AI without regulating contributor behavior.
We leverage GPT-5.4-mini~\cite{openai2026WEB}, a model designed for efficient high-volume workloads, to identify AI policy files according to these criteria.
Large Language Models (LLMs) can effectively annotate software engineering artifacts~\cite{ahmed2025MSR,jiang2026MSR,li2025ARXIV,nakashima2026ASE}, supporting their use for this large-scale classification task.
The classification prompts are available in our replication package~\cite{hamada2026replication}.
To validate the classifier, we compare its predictions with human labels for 334 randomly sampled candidate files (95\% confidence level, 5\% margin of error).
Two authors independently label each sample file as AI policy or non-AI policy with the same criteria and resolve disagreements through discussion.
Against the finalized human labels, the classifier achieves a precision of 78.1\%, a recall of 97.8\%, and an F1-score of 86.8\%.
Given its high recall, we apply the classifier to all 2,530 candidate files.
Finally, we manually validate every file classified as an AI policy file and remove false positives.
This process identifies 1,090 AI policy files in 1,012 repositories.

\smallskip
\noindent\textbf{\textit{Step 5: Characterize AI policies.}}
To understand the characteristics of AI policies in our dataset, we label 1,090 policy files from three perspectives adopted from prior work~\cite{hora2026ICSME}: (1) \textit{stance}, (2) \textit{AI disclosure}, and (3) \textit{human-in-the-loop}.
\textit{Stance} has three categories: \textit{welcome}, explicitly welcoming generative AI use in contributions; \textit{permitted}, allowing AI use without explicit encouragement or prohibition; and \textit{discouraged}, explicitly discouraging AI use.
\textit{AI disclosure} indicates whether contributors must disclose AI usage, while \textit{human-in-the-loop} indicates whether human oversight is required.
Two authors independently label 30 files per round, refining the criteria until achieving almost perfect agreement for each perspective (Cohen's $\kappa \geq 0.81$)~\cite{viera2005FM}.
In the third round, Cohen's $\kappa$ reaches 0.85 for \textit{stance}, 0.85 for \textit{AI disclosure}, and 1.00 for \textit{human-in-the-loop}.
The first author then labels the remaining files using the finalized criteria.
For repositories with multiple policy files, we aggregate file-level labels at the repository level (e.g., a repository is classified as requiring AI disclosure if any file imposes this requirement).

\begin{table}[t]
    \caption{Overview of our dataset.}
    \label{tab:policy-overview}
    \centering
    \scriptsize
    \renewcommand{\arraystretch}{1.35}
    \begin{tabular}{lrr}
        \hline
        Data & \#Repo & \%Repo \\
        \hline
        AI Policy & 1{,}012 & 100\% \\
        $\bullet$ AI is welcome & 312 & 30.8\% \\
        $\bullet$ AI is permitted & 565 & 55.8\% \\
        $\bullet$ AI is discouraged & 135 & 13.3\% \\
        \hline
        Human in the Loop & 681 & 67.3\% \\
        \hline
        AI Disclosure & 405 & 40.0\% \\
        \hline
    \end{tabular}
\end{table}

\smallskip
\noindent\textbf{Dataset Overview.}
Our dataset contains 1,090 AI policy files from 1,012 repositories.
To the best of our knowledge, this is the largest dataset of repositories with AI policies, covering over 2.5 times as many repositories as the largest dataset in prior work (i.e., 385 repositories~\cite{chen2026ARXIV}).
Table~\ref{tab:policy-overview} provides a dataset overview.
565 repositories (55.8\%) permit AI use in contributions without explicitly encouraging it, while 312 repositories (30.8\%) welcome its use.
In total, 877 repositories (86.7\%) allow GenAI contributions.
In contrast, 135 repositories (13.3\%) discourage AI use.
Moreover, 405 repositories (40.0\%) require disclosure of AI use, and 681 repositories (67.3\%) require human oversight for contributions.
\section{Preliminary Question}
\label{sec:preliminary-question}

\noindent\textit{PQ}: \textbf{To what extent are AI policies modified?}

\smallskip
\noindent\textbf{Motivation.}
AI policies are a recent addition to open-source governance~\cite{hora2026ICSME}, and may not yet have accumulated substantial maintenance activity.
Before examining their maintenance in detail, it is therefore necessary to establish whether these policies are updated after adoption and at what scale.
We examine the prevalence and recurrence of these updates to provide an empirical basis for subsequent analyses.

\smallskip
\noindent\textbf{Approach.}
To reliably trace policy histories, we exclude 33 repositories: policies hosted on external websites ($n=24$), renamed files that cannot be traced through current paths ($n=6$), and policies hosted on GitHub Wikis with separate revision histories ($n=3$).
This leaves 979 repositories for analysis.

We identify commits updating AI policies by tracing each file's history backward from the latest commit to 30 November 2022, the launch of ChatGPT.
If a policy is linked to another repository, we trace its history there.
Since contribution guidelines (e.g., \path{CONTRIBUTING.md}) may contain non-AI-related instructions, we use the same LLM as in Section~\ref{sec:data-collection} to classify candidate commits as policy updates or non-policy updates.
We randomly sample 368 of 8,225 candidate commits for validation (95\% confidence level and 5\% margin of error).
Two authors independently label all 368 commits and resolve disagreements through discussion.
The classifier achieves 89.5\% precision, 94.8\% recall, and a 92.1\% F1-score.
We then apply it to all candidate commits and manually validate all predicted policy updates.

To assess the prevalence of policy updates, we analyze (1) the proportion of repositories with at least one update and (2) the number of updates per repository.

\smallskip

\begin{figure}[t]
    \centering
    \includegraphics[width=0.8\columnwidth]{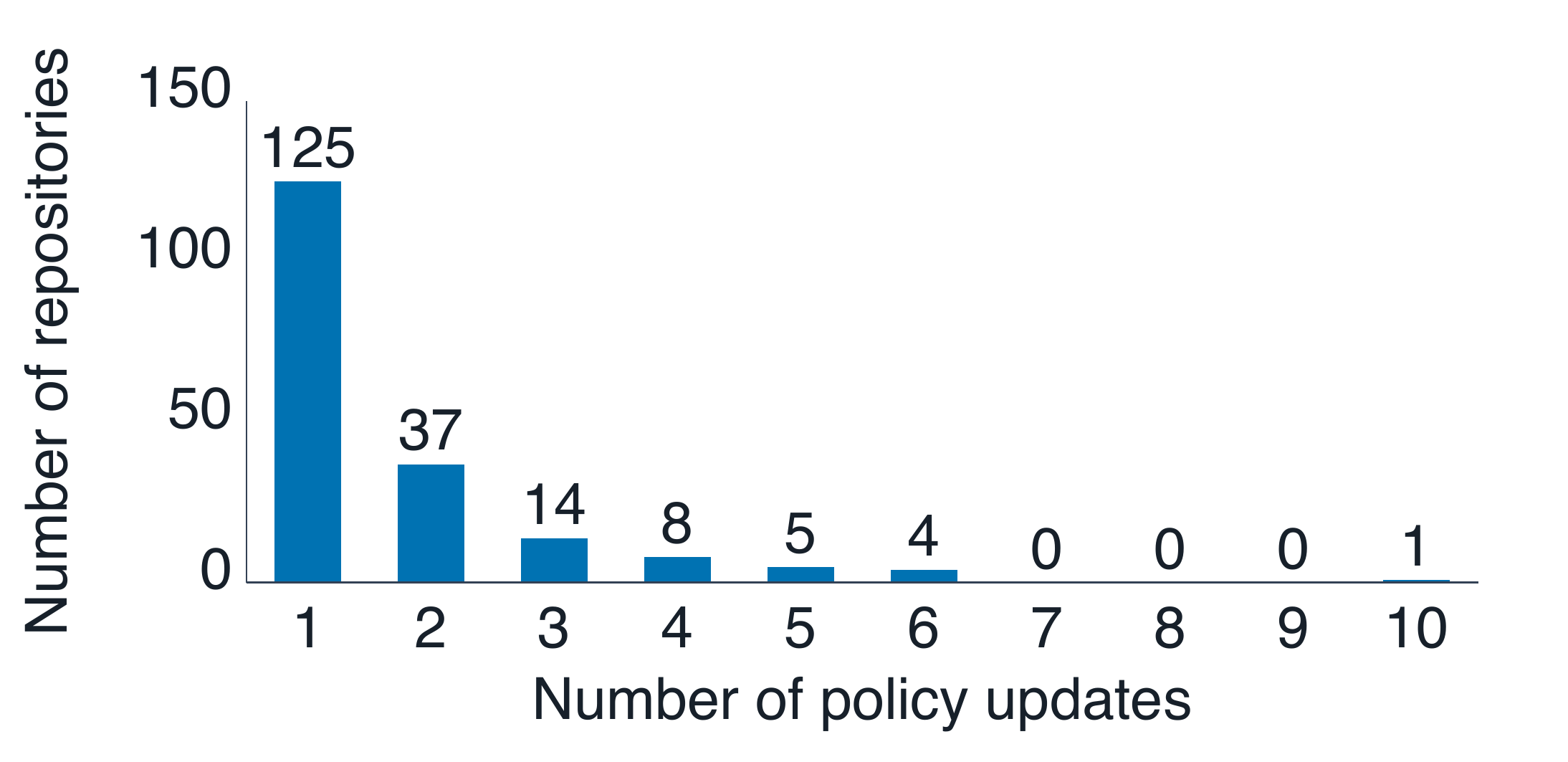}
    \caption{Distribution of the number of policy updates.}
    \label{fig:update-count}
\end{figure}

\noindent\textbf{Results.}
Among the 979 repositories, 194 repositories (19.8\%) update their policies at least once after adoption, whereas 785 repositories (80.2\%) show no policy updates.
Figure~\ref{fig:update-count} shows the distribution of update counts among the 194 repositories with at least one update.
Of these repositories, 125 repositories (64.4\%) update their policies once, while the remaining 69 repositories (35.6\%) update them repeatedly.
Despite their recent adoption, AI policies already show observable maintenance activity in a non-negligible proportion of repositories, motivating further analysis of how they are maintained.

\section{Research Questions}
\label{sec:research-questions}

Based on the update cases identified in Section~\ref{sec:preliminary-question}, we investigate how AI policies are maintained in two dimensions: (1) how they are modified, and (2) who maintains them.

\smallskip
\noindent\textit{RQ}\textsubscript{1}: \textbf{How are AI policies modified?}

\smallskip
\noindent\textbf{Motivation.}
Our preliminary analysis shows that AI policies can evolve after adoption, raising a follow-up question: \textit{when projects revise their AI policies, what do they actually change?}
Understanding these changes can help practitioners better assess the effort required to maintain AI policies and anticipate the types of maintenance activities they may need to perform.

\smallskip
\noindent\textbf{Approach.}
Following prior work~\cite{hata2022EMSE,hata2019ICSE,hirao2019FSE,nakashima2026ARXIV,nakashima2026MSR,wang2023EMSE,kondo2025ARXIV}, we perform open coding on the 332 unique update commits identified in Section~\ref{sec:preliminary-question} and construct a taxonomy of modification behaviors.
Because a commit can involve multiple types of modifications, each commit can be assigned multiple labels.

First, we develop an initial coding guide through open coding with a saturation criterion~\cite{miles1994}.
Two authors independently examine each commit message and diff, iteratively refining the codes through discussion.
We stop coding when no new codes emerge in 50 consecutive commits~\cite{hirao2019FSE,zanaty2018ESEM,kondo2025ARXIV}.
We reached saturation after 110 commits and found no new codes in 10 additional commits coded for validation (120 in total).

Second, to validate the coding guide’s reliability, two authors independently label 20 randomly sampled commits using the initial guide and measure inter-rater agreement with Cohen's $\kappa$~\cite{mchugh2012BM}.
After each round, they discuss disagreements and refine the guide until $\kappa \geq 0.81$.
Agreement reaches $\kappa=0.83$ in the fourth round (80 commits).

Finally, the first author applies the finalized coding guide to the remaining commits.
The labeled commits and representative examples of all modification behaviors are available in our replication package~\cite{hamada2026replication}.

\begin{table}[t]
    \caption{Modification behaviors for AI policies.}
    \label{tab:update-patterns}
    \centering
    \scriptsize
    \begin{tblr}{
        colspec={
            Q[l,m,wd=0.15\columnwidth]
            Q[l,m,wd=0.19\columnwidth]
            Q[l,m,wd=0.39\columnwidth]
            Q[r,m,wd=0.18\columnwidth]
        },
        colsep=2.2pt,
        rowsep=1.5pt
    }
        \hline
        Category & Sub-category & Definition & Commits (\%) \\
        \hline
        \SetCell[r=4]{m} Document Presentation & Rephrase \& Edit & Rewords text without changing its meaning. & 60 (18.1\%) \\
        & Format \& Clean & Changes Markdown formatting or text layout. & 59 (17.8\%) \\
        & Structural Format & Changes headings or content organization. & 51 (15.4\%) \\
        & Presentation Fix & Fixes grammar, typos, or Markdown syntax. & 18 (5.4\%) \\
        \hline
        Specification &  & Adds specific criteria, procedures, or examples. & 113 (34.0\%) \\
        \hline
        \SetCell[r=2]{m} Constraint & Tighten & Adds or strengthens requirements or prohibitions. & 163 (49.1\%) \\
        & Relax & Removes or weakens requirements or prohibitions. & 21 (6.3\%) \\
        \hline
        Version Update &  & Updates the specified AI model. & 1 (0.3\%) \\
        \hline
        \SetCell[r=2]{m} Stance & Relax & Changes the stance toward more permissive AI use. & 12 (3.6\%) \\
        & Tighten & Changes the stance toward less permissive AI use. & 7 (2.1\%) \\
        \hline
        Reference Management &  & Adds, updates, or removes references to related AI policies. & 21 (6.3\%) \\
        \hline
    \end{tblr}
\end{table}

\smallskip
\noindent\textbf{Results.}
We identify 11 modification behaviors (Table~\ref{tab:update-patterns}).
We discuss four key findings below.

\textbf{\textit{AI policies are often updated to strengthen constraints on AI use}.}
Table~\ref{tab:update-patterns} shows that 163 commits (49.1\%) tighten constraints on AI usage, whereas only 21 commits (6.3\%) relax them.
These updates add new restrictions or tighten existing requirements to better control how contributors use AI.
For example, a requirement was added to keep pull request and issue descriptions concise, explicitly noting that AI-generated descriptions can be verbose and burden reviewers~\cite{mochaCommitEfe6167}.
This finding suggests that projects may find it difficult to anticipate all necessary requirements when adopting AI policies.

\textbf{\textit{Changes to project stances toward AI use are uncommon.}}
Only 12 commits (3.6\%) make the policy more permissive of AI use, while 7 commits (2.1\%) make it more restrictive.
In contrast, 163 commits (49.1\%) tighten specific constraints on AI use, suggesting policy updates tend to adjust conditions for AI use rather than change a project’s basic position toward it.

\textbf{\textit{AI policies are also revised to clarify existing guidance.}}
\textit{Specification} is the second most frequent behavior, accounting for 113 commits (34.0\%), indicating that maintaining an AI policy involves both revising rules and reducing ambiguity to help contributors understand and follow them.
For example, a policy allowing rejection of low-effort or largely autonomous AI contributions without review replaced ``\textit{direct commits from OpenClaw or other AI assistants}'' with ``\textit{25,000-line PRs},'' making the rejection criteria more concrete~\cite{transmuteCommit0f6e921}.

\textbf{\textit{The presentation of AI policies is revised in several ways.}}
We identify four types of presentation updates: \textit{Rephrase \& Edit}, \textit{Format \& Clean}, \textit{Structural Format}, and \textit{Presentation Fix}.
These behaviors align with prior work showing that software documentation maintenance also involves presentation improvements~\cite{gao2025TSE}.
For example, a \textit{Format \& Clean} update changed ``\textit{Disclose that you are using AI}'' to ``\textit{**Disclose that you are using AI**}'' regarding AI-generated contributions, adding emphasis without altering its meaning~\cite{f3dCommitDe8d118}.

\begin{answerbox}{Answer to RQ1}
AI policies are often modified by strengthening specific requirements on AI use (49.1\%) or clarifying existing guidance (34.0\%), while changes to a project's stance toward AI use are relatively uncommon.
\end{answerbox}

\medskip
\noindent\textit{RQ}\textsubscript{2}: \textbf{Who maintains AI policies?}

\smallskip
\noindent\textbf{Motivation.}
Identifying who makes the changes observed in RQ1 helps explain how AI policies evolve in practice and can inform the design of automated maintenance tools.

Although coding agents can autonomously perform development tasks~\cite{robbes2026TOSEM,li2025ARXIV}, whether they maintain policies governing their use remains unclear.
Their involvement can indicate whether policy maintenance is entering agentic development workflows and where human oversight remains necessary.

Core developers typically have extensive project knowledge and play key roles in project evolution~\cite{licorish2014IST,giuri2008RP}.
Comparing their contributions with those of peripheral developers can reveal whether policy maintenance relies on such knowledge and governance authority or can be shared more broadly.

\smallskip
\noindent\textbf{Approach.}
We examine (1) whether updates are made by coding agents or humans and (2) whether human authors are core or peripheral developers.
Following prior work~\cite{robbes2026TOSEM,fan2025FSE}, we exclude 13 automation-bot commits (e.g., GitHub Actions) from 332 updates in Section~\ref{sec:preliminary-question}, leaving 319 commits.

To identify updates made by coding agents, we inspect commit authors and \texttt{Co-authored-by} trailers~\cite{robbes2026TOSEM}.
For a fair comparison, we exclude two commits made before 1 January 2025, when coding agents had not yet become widely used in software development~\cite{robbes2026TOSEM,li2025ARXIV}, resulting in 317 updates.

Following prior work~\cite{fan2025FSE,kaur2022JSE}, we identify core developers based on the commit history before each policy update.
We rank developers by their prior commit counts and select them in descending order until their cumulative share reaches 80\% of all prior commits.
Even if they are included in the cumulative 80\%, developers who account for less than 5\% of all prior commits are not classified as core developers.
To assess human maintenance, we analyze updates classified as human-authored using the procedure described above.

\smallskip
\noindent\textbf{Results.}
\textbf{\textit{AI policies are predominantly maintained by human developers.}}
277 commits (87.4\%) are made by human developers, while only 40 (12.6\%) are made by coding agents.
Although humans make most updates, this finding suggests that coding agents now help maintain rules on their own use.

\textbf{\textit{AI policy maintenance is concentrated among core developers.}}
Of the 277 human-authored commits, 202 (72.9\%) are made by core developers, while 75 (27.1\%) are made by peripheral developers.
At this early stage, this result suggests that AI policy maintenance is mainly handled by developers with central roles in the project.

\begin{answerbox}{Answer to RQ2}
    AI policy maintenance remains predominantly human-driven (87.4\%), with human-authored updates concentrated among core developers (72.9\%).
\end{answerbox}

\section{Future Work}
\label{sec:future-work}

\textbf{\textit{Researchers should study the longitudinal evolution and effects of policy maintenance.}}
Although our findings show that AI policies are already being updated (PQ), they provide an early snapshot of AI policy maintenance.
Indeed, of the 979 repositories in Section~\ref{sec:preliminary-question}, 684 (69.9\%) introduced their AI policies on or after 1 January 2026.
As these policies mature and accumulate longer histories, researchers should examine whether maintenance patterns stabilize, shift, or accelerate. 
In addition, although changes in project stances on AI use are uncommon (RQ1), researchers should investigate how such changes affect contributor behavior and maintainer workload.

\textbf{\textit{Researchers should investigate what triggers AI policy updates for developing automated tools.}}
As AI technologies and their applications evolve, AI policies may become outdated or incomplete, similar to other project documentation (e.g., README~\cite{gao2026ARXIV} and CONTRIBUTING files~\cite{zheng2026ARXIV}).
Our findings show that maintenance remains predominantly human-driven (RQ2), motivating automated tools to support developers in keeping policies up to date.
The taxonomy developed in RQ1 describes how projects modify AI policies and provides a basis for examining what triggers these changes.
For example, a project with explicit security requirements revised its AI policy from conditionally permitting AI assistance to explicitly welcoming its use~\cite{glpiCommit9d7249a}.
Investigating the circumstances behind such changes could reveal why projects reconsider their policies.
Linking triggers to modification behaviors can inform the development of automated tools that detect when policy updates are needed and recommend appropriate revisions.

\section{Threats to Validity}
\label{sec:threats-to-validity}

\noindent\textbf{Construct Validity.}
We analyze only contribution guidelines and explicit AI policy files, so we may miss policies elsewhere (e.g., in pull request templates).
Using only commit authors and \texttt{Co-authored-by} trailers may lead us to overlook coding agent involvement without explicit attribution.

\noindent\textbf{Internal Validity.}
To mitigate subjectivity in the manual coding for RQ1, two authors independently coded multiple batches, discussed disagreements, and refined the coding guide until almost perfect agreement was achieved.

\noindent\textbf{External Validity.}
Our dataset covers 1,090 AI policy files from 1,012 engineered GitHub repositories; therefore, our findings primarily reflect active GitHub projects and may not generalize to smaller or non-GitHub communities.

\section{Conclusion}
\label{sec:conclusion}

This paper presents a preliminary study of AI policy maintenance in open-source projects.
We find that projects already update AI policies, often by tightening requirements, and that maintenance remains human-driven and concentrated among core developers.
As future work, we plan to study how policies evolve over the long term, what triggers changes, and how changes affect contributor behavior and maintainer workload.
\section*{Acknowledgment}
We gratefully acknowledge the financial support of: (1) JSPS for the KAKENHI grants (JP24K02921, JP25K03100, JP25K22845, JP26H02500); (2) Japan Science and Technology Agency (JST) as part of Adopting Sustainable Partnerships for Innovative Research Ecosystem (ASPIRE), Grant Number JPMJAP2415, and (3) the Inamori Research Institute for Science for supporting Yasutaka Kamei via the InaRIS Fellowship.

\bibliographystyle{IEEEtran}
\bibliography{references}

\end{document}